\documentclass[reprint,amsmath,amssymb,aps,prl,superscriptaddress,nolongbibliography]{revtex4-2}
\newif\ifincludesupplement
\includesupplementtrue
\usepackage{graphicx}
\usepackage{bm}
\usepackage{xcolor}
\usepackage[colorlinks=true,allcolors=blue]{hyperref}
\newcommand{\lnZ}{\ln Z}
\newcommand{\acoef}[3]{a_{#1,#2;#3}}
\newcommand{\Zg}{Z_{\rm grav}}

\newcommand{\tS}{\tilde S}
\newcommand{\tT}{\tilde T}

\newcommand{\ie}{\textit{i.e.},\ }

\begin{document}

\title{Rotating conformal boundaries in gravity: locality and vanishing Weyl anomalies}

\author{Dami\'an A. Galante}
\email{damian.galante@kcl.ac.uk}
\affiliation{Department of Mathematics, King's College London, Strand, London WC2R 2LS, UK}

\author{Robert C. Myers}
\email{rmyers.perimeter@gmail.com}
\affiliation{Perimeter Institute for Theoretical Physics, 31 Caroline Street North, Waterloo, ON N2L 2Y5, Canada}

\author{Bruno Sivilotti}
\email{b.sivilotti@df.uba.ar}
\affiliation{Universidad de Buenos Aires, Departamento de F\'isica and IFIBA-CONICET, 1428 Buenos Aires, Argentina}

\author{Themistocles Zikopoulos}
\email{tzikopoulos@g.harvard.edu}
\affiliation{Jefferson Physical Laboratory, Harvard University, Cambridge, MA 02138, USA}

\date{\today}

\begin{abstract}
We investigate whether Einstein gravity in a finite region admits a local boundary description, using the semiclassical Euclidean path integral. In five bulk dimensions with boundary $S^1\times S^3$, we impose conformal boundary conditions by fixing the conformal class of the boundary metric and the trace of the extrinsic curvature, while allowing for rotation and squashing of the three-sphere. We compute the leading semiclassical partition function of rotating saddles at high temperature and large spin, and compare it with the universal structure that locality imposes on a conformal field theory (CFT) in this regime. With vanishing cosmological constant, the gravitational partition function exhibits the restricted dependence on rotation and squashing required by locality, with its high temperature expansion coefficients satisfying the linear relations recently derived for local CFTs. Moreover, both Weyl anomaly coefficients vanish, $a=c=0$. This structure persists perturbatively for either sign of the cosmological constant. Our results support a local CFT dual for gravity with conformal boundary conditions, which has a parametrically large thermal entropy but vanishing Weyl anomalies at leading semiclassical order.
\end{abstract}
\maketitle

Holography in anti-de Sitter (AdS) space relates quantum gravity to a local conformal field theory (CFT) at asymptotic infinity. Whether gravity in a finite region admits a similarly local boundary description is much less understood. Finite Dirichlet walls have been related to non-local $T\bar T$-type deformations~\cite{Smirnov:2016lqw,Cavaglia:2016oda,McGough:2016lol,Taylor:2018xcy,Hartman:2018tkw}, but also to mixed conditions at the AdS boundary~\cite{Guica:2019nzm}. However, fixing the full induced metric at a Dirichlet wall generally fails to define an elliptic Euclidean boundary value problem, obstructing the usual semiclassical expansion about gravitational saddles~\cite{Avramidi:1997sh, Anderson:2006lqb,Witten:2018lgb}.

Another option concerns conformal boundary conditions (CBCs), which instead fix the conformal class $[h]$ of the induced metric and the trace $K$ of its extrinsic curvature~\cite{York:1972sj}. CBCs define an elliptic Euclidean problem~\cite{Anderson:2006lqb,Witten:2018lgb} and have attracted growing interest in mathematics and high-energy physics~\cite{ An:2021fcq,Fournodavlos:2021eye,Coleman:2020jte,Anninos:2023epi,Liu:2024ymn, Anninos:2024wpy,Banihashemi:2024yye,Anninos:2024xhc,Liu:2025xij,Banihashemi:2025qqi, Galante:2025tnt, Allameh:2025gsa,AbouHamdan:2026, Anninos:2026bmd,Arias:2026csl}. In particular, AdS$_3$ gravity with CBCs has been conjectured to be dual to a holographic CFT$_2$ coupled to timelike Liouville theory, with a dressed $T\bar T$-like deformation~\cite{Allameh:2025gsa}. No microscopic analogue has been proposed in higher dimensions.

At high temperatures, CBC saddles with boundary $S^1 \times S^{d-1}$ exhibit extensive behaviour,
\begin{equation}\label{eq:extensive}
\lnZ_\text{grav}\simeq c_0\,\frac{\mathrm{Vol}(S^{d-1})}{\tilde\beta^{\,d-1}}\,,\, c_0=\frac{\ell^{d-1}}{16\pi G_N}\Big(\frac{4\pi}{d}\Big)^{d}\zeta(K)^{d-1}\,,
\end{equation}
where $\tilde\beta$ is the inverse temperature in units of the sphere radius, $G_N$ is Newton's constant, the cosmological constant is given by $|\Lambda|=d(d-1)/2\ell^2$, and $\zeta(K)=d/(K\ell+\sqrt{K^2\ell^2\pm d^2})$, where the $\pm$ matches the sign of $\Lambda$ \cite{Anninos:2023epi,Anninos:2024wpy,Anninos:2024xhc,Banihashemi:2024yye,Banihashemi:2025qqi, themis}.  This term is the leading contribution in an expansion in $\tilde{\beta}^2$, as expected for a local boundary theory \cite{Jensen:2012hydrodynamics,Banerjee:2012equilibrium,Benjamin:2023qsc}. Further, a conformal fluid description also emerges in the large-$K\ell$ limit \cite{Bredberg:2011xw,Anninos:2011zn,Anninos:2025zgr}. All these observations motivate a local boundary description.

Adding rotation \cite{Adam:2011dn} provides a sharper test  of locality by probing the subleading terms, which are constrained by the thermal effective action \cite{Banerjee:2012equilibrium,Jensen:2012hydrodynamics,Benjamin:2023qsc}. This action, obtained by integrating out the thermal circle at high temperatures, expresses $\ln Z$ in terms of spatial background fields. In four boundary dimensions, refs.~\cite{Advant:2026,Advant:2026zft} recently derived an infinite family of linear relations among the coefficients of the high temperature expansion on a rotating $S^1\times S^3$, including one that determines the Weyl anomaly coefficient $a$ \cite{HigherDimNote}.

We test this structure against five-dimensional gravity with CBCs through two complementary approaches: the round three-sphere with independent angular velocities, and a homogeneously squashed three-sphere with equal angular velocities. In flat space, a direct high temperature construction in the first case gives $a=0$ and satisfies all the locality relations derived by \cite{Advant:2026, Advant:2026zft} through the fifth subleading order. An exact equal-spin construction gives $c=0$ and satisfies constraints on the joint dependence on squashing and rotation. These relations continue to hold to  high orders in an expansion for small cosmological constants of either sign. These results constrain a putative dual to reproduce a local thermal sector with a parametrically large thermal entropy coefficient $c_0$ and vanishing leading Weyl anomalies. \smallskip

\noindent{\bf Thermal effective actions with spin:}
Throughout, $Z$ denotes the thermal partition function evaluated by a Euclidean path integral on a twisted $S^1\times S^3$, which we compare directly with our gravitational calculations. We choose the boundary representative conformal class
\begin{align}\label{eq:class}
[h]=\big[&d\tau^2+\mathfrak r^2\big(d\theta^2+\sin^2\theta\,d\phi_1^2
+\cos^2\theta\,d\phi_2^2\nonumber\\
&+(\lambda-1)(\sin^2\theta\,d\phi_1+\cos^2\theta\,d\phi_2)^2\big)\big],
\end{align}
where $0\le\theta\le\pi/2$, $\phi_i\sim\phi_i+2\pi$, and $\lambda>0$ scales the Hopf fibre, with $\lambda=1$ giving the round sphere. The thermal circle is defined by the identification
\begin{equation}\label{eq:twist}
(\tau,\phi_1,\phi_2)\sim(\tau+\beta,\phi_1-i\tilde\beta\omega_1,
\phi_2-i\tilde\beta\omega_2),
\end{equation}
with $\tilde\beta=\beta/\mathfrak r$ and dimensionless angular velocities $\omega_i$. Imaginary $\omega_i$ give a real Euclidean geometry. We can analytically continue $Z$ to real $\omega_i$, provided the thermal Killing vector remains timelike everywhere. For $\lambda\geq1$, or $\lambda\in(0,1)$ with equal spins, this condition reads $\lambda\omega_i^2<1$.

First we choose a representative of $[h]$ in which the proper length of the thermal circle, and hence the local inverse temperature, is uniformly equal to $\tilde\beta$ over the sphere. We denote the partition function in this uniform-temperature conformal frame by $Z^{\rm rot}$. For a local CFT, integrating out the thermal circle yields a high temperature expansion of $\ln Z^{\rm rot}$, with successive powers of $\tilde\beta^2$ multiplying local operators of increasing dimension
\cite{Banerjee:2012equilibrium,Jensen:2012hydrodynamics,Benjamin:2023qsc},
\begin{equation}\label{eq:eft}
\ln Z^{\rm rot}=\int d^3x\sqrt{\hat g}\left[
\frac{c_0}{\tilde\beta^3}-\frac{c_1\hat R+c_2F^2}{\tilde\beta}+\cdots\right].
\end{equation}
Here $\hat g$ is the reduced spatial metric, $F$ is the thermal Kaluza--Klein (KK) field strength, and the Wilson coefficients $c_i$ are independent of the background. We consider a parity-even local derivative expansion, treating anomalous terms separately.

For $\lambda=1$, the Weyl rescaling from the metric \eqref{eq:class} to the uniform-temperature representative produces an anomalous term \cite{AnomNote}
\begin{equation}\label{eq:shift}
\ln Z=\ln Z^{\rm rot}+\frac{a\,\tilde\beta}{12}\,
\frac{(x_1-x_2)^2}{x_1x_2},\quad x_i=1-\omega_i^2.
\end{equation}
At high temperatures, the leading round-sphere contribution \eqref{eq:extensive} becomes $\lnZ\simeq2\pi^2c_0/(\tilde\beta^3x_1x_2)$~\cite{Bhattacharyya:2007vs}.
Local conformal flatness at $\lambda=1$ restricts the independent contributions at each order in eq.~\eqref{eq:eft}, and the high temperature expansion takes the form~\cite{Advant:2026}
\begin{equation}\label{eq:lnZ}
\lnZ=-\frac{1}{\tilde\beta^3x_1x_2}\sum_{q\ge0}\tilde\beta^{2q}S_q,\;
S_q=\!\!\!\sum_{m+n\le q}\!\!\!\acoef{m}{n}{q-m-n}x_1^mx_2^n,
\end{equation}
with theory-dependent coefficients $\acoef{m}{n}{p}=\acoef{n}{m}{p}$. Locality requires $S_q$ to be a polynomial in $x_i$ of degree at most $q$.
Further, locality and local conformal flatness (for $\lambda=1$) impose linear relations among the coefficients \cite{Advant:2026,Advant:2026zft}. One simple example is \footnote{The coefficient of $a$ differs from that in \cite{Advant:2026} because the path integral shifts the vacuum energy -- see \cite{CBCSupplement}.}
\begin{align}\label{eq:rel}
&\frac{q(q-1)}6\acoef00q+(q-1)\acoef10{q-1}\\
&\hspace{18mm}+\acoef20{q-2}+\acoef11{q-2}
=\frac{a}{12}\,\delta_{q,2},\quad q\ge2\,.\nonumber
\end{align}
There are $\lfloor q^2/12+q/6+1/3\rfloor$ relations at each order $q$, obtainable from a cyclic sum rule \cite{Advant:2026zft}. 

On the other hand, squashing the non-rotating three-sphere generates non-zero Weyl curvature, giving access to the anomaly coefficient $c$ \cite{AnomNote}. For equal spins, $\omega_1=\omega_2=\Omega$, the geometry remains homogeneous and the thermal Killing vector has constant squared norm $x=1-\lambda\Omega^2$. Including the anomalous contribution to $Z^{\text{rot}}$, and the contribution from the constant Weyl rescaling,  we have \cite{CBCSupplement}
\begin{equation}\label{eq:clog}
\ln Z_{\rm anom}=\frac{4\,c}{3}\sqrt{\lambda}(\lambda-1)^2
\tilde\beta\ln\tilde\beta^2 x\,.
\end{equation}
Homogeneity ensures the reduced scalar invariants are spatially constant, and locality then restricts the remaining high temperature and spin expansion to 
\begin{align}\label{eq:squashedpoly}
\ln Z&=\ln Z_{\rm anom}-\frac{\sqrt{\lambda}}{\tilde\beta^3x^2}
\sum_{q\geq0}\tilde\beta^{2q}T_q(\lambda,x)\,,\nonumber\\
T_q(\lambda,x)&=\sum_{n=0}^q\sum_{m=q-n}^q
b_{m,n;q}\lambda^nx^m\,.
\end{align}
Our normalization ensures $T_q(1,x)=S_q(x,x)$, directly connecting the squashed- and round-sphere expansions. This dependence on squashing and rotation yields one additional linear constraint at each order,
\begin{equation}\label{eq:squashedrel}
\left.(3\partial_\lambda+q)T_q(\lambda,x)\right|_{\lambda=x=1}=0,
\qquad q\ge1,
\end{equation}
which also follows from isotropy and scaling at the static round sphere (End Matter). \smallskip

\noindent{\bf Einstein gravity with CBCs:}
For a $(d+1)$-dimensional bulk, consider the Euclidean action
\begin{equation}\label{eq:action}
I=-\frac1{16\pi G_N}\left[\int_M\sqrt g\,(R-2\Lambda)
+\frac2d\int_{\partial M}\sqrt h\,K\right],
\end{equation}
with $\Lambda=\pm d(d-1)/2\ell^2$ and $K$ defined using the outward normal. 
The boundary term is $1/d$ times the Gibbons-Hawking-York term~\cite{York:1972sj,Gibbons:1976ue}. With this coefficient, the action is stationary under variations that hold $[h]$ and $K$ fixed, as CBCs require~\cite{An:2021fcq, Odak:2021axr}. We denote the gravitational path integral with these boundary conditions as $\Zg$, and at leading order in $G_N$, $\ln\Zg\simeq-I$ evaluated on the dominant saddle.

We set $d=4$ and take $\partial M\simeq S^1\times S^3$ with the conformal class~\eqref{eq:class}, identification~\eqref{eq:twist}, and constant $K$. Now we seek smooth solutions filling these boundary conditions. The solution determines the Weyl factor in $h_{mn}=e^{2\boldsymbol\omega}[h]_{mn}$. We restrict to saddles preserving the boundary symmetries, \ie $\boldsymbol\omega$ is constant for equal spins and may depend on $\theta$ for unequal spins. Symmetry-breaking saddles may exist but are assumed to be subdominant at high temperatures \footnote{In $d=2$ with $\Lambda<0$, saddles with a varying Weyl factor along a torus cycle can dominate for $2<K\ell<3/\sqrt2$~\cite{AbouHamdan:2026}. We expect no such behaviour in higher dimensions.}.

We first consider the flat-space limit $K\ell\to\infty$, where $1/K\ll\ell$ reduces the problem to Ricci-flat gravity in a cavity~\cite{Banihashemi:2024yye,Anninos:2025zgr}.
With $R=\Lambda=0$, only the boundary term in eq.~\eqref{eq:action} contributes to the on-shell action,
\begin{equation}\label{eq:flatZ}
\ln\Zg=\frac{K\,\mathrm{Vol}(\partial M)}{32\pi G_N}
=\frac{\mathcal F(\tilde\beta,\omega_i,\lambda)}{G_NK^3}.
\end{equation}
By the first equality, the boundary Weyl factor determines the partition function. The second equality follows from the scaling similarity of the classical theory in flat space under $g_{\mu\nu}\to\alpha^2g_{\mu\nu}$, which results in $K\to K/\alpha$ and $I\to\alpha^3 I$. \smallskip

\noindent{\bf Unequal-spin saddles:}
For independent angular velocities on the round sphere ($\lambda=1$), the bulk equations depend on a radial coordinate and $\theta$. We solve them in a high temperature gradient expansion, keeping both angular velocities arbitrary. The leading geometry is a Rindler wedge boosted by the local boundary velocity~\cite{Banihashemi:2024yye}. At each order, the new fields satisfy linear radial equations sourced by lower orders, with smoothness and CBCs determining the solution uniquely. With a suitable radial coordinate, the fields are polynomials of bounded degree, making the calculation algebraic (End Matter).

Writing $z=\sin^2\theta$ and $e^{2\boldsymbol\omega}=(2\pi/K\tilde\beta)^2\mathcal P(z)$, we define
\begin{equation}\label{eq:Qexp}
\ln\Zg=-\frac{\pi^5}{G_NK^3\tilde\beta^3x_1x_2}
\sum_{q\ge0}\tilde\beta^{2q}\,\tilde S_q(x_1,x_2),
\end{equation}
where $\tS_q=G_NK^3\,S_q/\pi^5$. Eq.~\eqref{eq:flatZ} then gives
\begin{equation}\label{eq:Qint}
\sum_q\tilde\beta^{2q}\tS_q
=-x_1x_2\int_0^1 dz\,\mathcal P(z)^2.
\end{equation}
The leading solution $\mathcal P^{(0)}=[zx_1+(1-z)x_2]^{-1}$ yields $\tS_0=-1$, reproducing eq.~\eqref{eq:extensive} with $c_0=\pi^3/(2G_NK^3)$. The $q=2$ result relevant for determining $a$ is
\begin{align}\label{eq:Q2}
\tS_2=\tfrac1{128\pi^4}\big[&-9+27\,(x_1+x_2)-141\,(x_1^2+x_2^2) \nonumber\\
&+117\,x_1x_2\big].
\end{align}
Then the $q=2$ relation~\eqref{eq:rel} may be written as
\begin{equation}\label{eq:a0}
\frac{G_NK^3}{4\pi}a=\frac{-9+81-423+351}{128}=0\,.
\end{equation}
Thus $a=0$ at leading semiclassical order. All locality relations at $q=3,4,5$ also hold exactly \cite{CBCSupplement}. 

We extend the construction to non-zero $\Lambda$ through a double expansion in $\tilde\beta^2$ and $1/(K\ell)^2$, with the boosted Rindler wedge replaced by a locally boosted planar horizon~\cite{Banihashemi:2025qqi}. For $\Lambda<0$, the relevant region lies between a black-hole horizon and the wall, while for $\Lambda>0$, the extensive saddle is the cosmic patch between the wall and a cosmological horizon~\cite{Anninos:2024wpy}. With this double expansion, we found that the locality relations at orders $2\leq q\leq 5$ persist through order $(K\ell)^{-2(8-q)}$ for either sign of $\Lambda$. In particular, the $q=2$ relation continues to yield $a=0$ through order $(K\ell)^{-12}$. Numerical calculations at finite $K\ell$ for $\Lambda<0$ provide additional checks \cite{GMSZ:toappear}.

For $\Lambda<0$, the limit $K\ell\to4$ sends the wall to the AdS conformal boundary, recovering Kerr-AdS$_5$~\cite{Hawking:1998kw}. However, some coefficients in the high temperature expansion diverge as $K\ell\to4$, indicating that the high temperature and asymptotic-boundary limits need not commute. Thus, the usual holographic anomaly at the AdS boundary need not conflict with our finite-wall results. This singular limit is analyzed in \cite{GMSZ:toappear}. \smallskip

\noindent{\bf Equal-spin saddles:} Returning to the flat-space limit, we consider the case of a homogeneously squashed three-sphere with equal angular velocities to determine the $c$-anomaly. An analytic solution describing a rotating KK black hole with a squashed horizon~\cite{Ishihara:2005dp,Wang:2006nw}, provides the four independent parameters needed to accommodate the boundary data $(\tilde\beta,\Omega,\lambda,K)$. The metric and the map connecting the bulk and boundary parameters are given in the End Matter.

As shown there, both the boundary map and the on-shell action are algebraic, precluding logarithms of $\tilde\beta$. Hence, comparing with eq.~\eqref{eq:clog}, the anomalous contribution to $\ln\Zg$ vanishes and we conclude that $c=0$ at leading semiclassical order throughout the flat-space branch, not just in the high temperature regime.

With $\mathfrak r=1$, the constant Weyl factor gives $\ln\Zg=\pi\sqrt\lambda\,\tilde\beta K e^{4\boldsymbol\omega}/(16G_N)$. Inverting the boundary map at high temperature yields
\begin{equation}\label{eq:pN}
\ln\Zg=-\frac{\pi^5\sqrt\lambda}{G_NK^3\tilde\beta^3x^2}
\sum_{q\ge0}\tilde\beta^{2q}\,\tilde T_q(\lambda,x)\,,
\end{equation}
where $\tT_q=G_NK^3\,T_q/\pi^5$.
Expanding the analytic solution for large temperature then yields $\tT_0=-1$ and
\begin{align}\label{eq:p12}
\tT_1&=\tfrac1{4\pi^2}[(\lambda-8)x+\lambda]\,,\nonumber\\
\tT_2&=\tfrac1{128\pi^4}\big[-9\lambda^2+2\lambda(32-5\lambda)x\nonumber\\
&\hspace{18mm}-(5\lambda^2-64\lambda+224)x^2\big]\,.
\end{align}
The normalization parallels that in eq.~\eqref{eq:Qexp}, and so verifying $\tT_q(1,x)=\tS_q(x,x)$ provides an internal consistency check of our calculations. We have shown the explicit results through $q=5$ satisfy both the restricted polynomial structure~\eqref{eq:squashedpoly} and the linear relation~\eqref{eq:squashedrel} \cite{CBCSupplement}. For example, at $q=5$, only twenty-one of the thirty-six possible monomials are permitted, and the gravitational result exhibits precisely this support.

\smallskip

\noindent{\bf Discussion:}
Our gravitational calculations satisfy a variety of non-trivial constraints imposed by a local thermal effective action for a conformal theory. For independent angular velocities on the round sphere, all tested locality relations hold exactly in the flat-space limit and persist to high orders in the expansion for small cosmological constant of either sign. The equal-spin saddles also exhibit the restricted dependence on squashing and rotation required by locality. Further, these complementary calculations yield vanishing Weyl anomaly coefficients, $a=c=0$, in the flat-space limit. Taken together, our results support a local conformal dual for gravity with CBCs, with parametrically large thermal entropy but vanishing Weyl anomalies at leading semiclassical order.

We have extended our analysis to include a non-vanishing perturbative $\Lambda$ of either sign. We have also extended our calculations to introduce squashing for the unequal spin case, as will be described in~\cite{GMSZ:toappear}. With simultaneous squashing and independent angular velocities, the boundary geometry is no longer conformally flat and the reduced thermal geometry is generically inhomogeneous. As a result, even the leading ideal-fluid contribution exhibits non-polynomial dependence on the angular velocities, and the symmetry under independent spin reversals is lost, allowing dependence on $\omega_1\omega_2$. Nevertheless, locality constrains the functional dependence of the high temperature expansion through a finite set of background-independent Wilson coefficients at each derivative order~\cite{JyotNote}. This more general geometry thus provides further tests of locality and may distinguish invariants that are degenerate on the backgrounds considered here.

The vanishing of the Weyl anomaly coefficients may at first seem surprising. However, with CBCs the boundary Weyl factor remains dynamical and presumably has to be integrated over in the path integral of the putative dual theory. In turn, vanishing Weyl anomalies is a necessary condition for that theory to be consistent quantum mechanically. This raises the question of what can account for a parametrically large $c_0$ with $a=c=0$, in contrast to conventional unitary holographic CFTs, where these coefficients scale together. A clue comes from the proposed dual in $d=2$, which couples a matter holographic CFT to timelike Liouville theory with a dressed $T\bar T$ deformation~\cite{Allameh:2025gsa}. The Liouville field describes the dynamical boundary Weyl factor. Its large negative central charge cancels the matter contribution, while its deformed equation of motion reproduces the bulk Hamiltonian constraint in the semiclassical limit. In Lorentzian signature, the Hamiltonian constraint in $d=4$ yields~\cite{Anninos:2024xhc}
\begin{equation}\label{eq:weyldynamics}
\begin{aligned}
&\mathcal{D}_m\mathcal{D}^m\boldsymbol{\omega}
+\mathcal{D}_m\boldsymbol{\omega}\,\mathcal{D}^m\boldsymbol{\omega}
-\tfrac{1}{6}\,R\\
&-\tfrac{32\pi^2G_N^2}{3}\,T^{mn}T_{mn}\,e^{-6\boldsymbol{\omega}}
+\big(\tfrac{1}{8}K^2+\tfrac13\Lambda\big)e^{2\boldsymbol{\omega}}=0,
\end{aligned}
\end{equation}
where $R$, $\mathcal{D}_m$ and all contractions refer to a fixed Lorentzian representative $[h]_{mn}$, and $T_{mn}$ is the conformal Brown--York stress tensor \cite{Odak:2021axr}, conserved and traceless for constant $K$. The coupling of the Weyl factor to $T^{mn}T_{mn}$ is reminiscent of higher-dimensional $T\bar T$-like deformations~\cite{McGough:2016lol,Hartman:2018tkw}. Eq.~\eqref{eq:weyldynamics} thus provides a candidate semiclassical equation of motion for a four-dimensional analogue of timelike Liouville theory. Whether such a theory can cancel both Weyl anomalies while retaining locality and a large thermal coefficient $c_0$ is an intriguing open question.

Several extensions would broaden the support for a local conformal dual. An important test of our results would be the calculation of stress-tensor correlators \cite{chawa}. In particular, $c=0$ predicts a vanishing two-point function in a symmetry-preserving vacuum, at leading semiclassical order, as found for three-dimensional gravity with CBCs~\cite{Allameh:2025gsa}. It would be particularly interesting to understand how this prediction is reconciled with propagating gravitons in the five-dimensional bulk studied here. Stress-tensor three-point functions \cite{Osborn:1993cr,Erdmenger:1996yc} and/or conformal collider observables \cite{Hofman:2008ar,Moult:2025} would probe both $a$ and $c$, as well as additional CFT data. It would also be interesting to recover our hydrostatic Wilson coefficients in a dynamical conformal fluid description~\cite{Anninos:2025zgr}, thereby extending our tests of locality beyond equilibrium. While challenging, the one-loop partition function would test whether the local thermal structure survives beyond leading semiclassical order. 

Lastly, the relation between the causal properties of Lorentzian gravity with CBCs and the evidence for locality found here remains to be understood. In particular, CBCs can admit dynamical modes whose growth rates increase with angular momentum~\cite{Anninos:2023epi, Liu:2024ymn, Liu:2025xij}. Umbilic boundaries appear to have better causal properties \cite{Fournodavlos:2021eye,Anninos:2026bmd,Arias:2026csl}, but extending this analysis to rotating saddles presents a challenge, since umbilic walls carry no angular momentum. These issues deserve further investigation. \smallskip

\noindent{\bf Acknowledgments:}
We thank Weam Abou Hamdan, Dionysios Anninos, Silvia Georgescu, Diego Hofman, Chawakorn Maneerat, Shiraz Minwalla, Jyotirmoy Mukherjee, Guillem P\'erez-Nadal and Edgar Shaghoulian for useful discussions.~We also thank the participants of the workshop ``Holographic Universe 2026'' at the Yukawa Institute for Theoretical Physics, Kyoto University, where the discussions initiating this project took place. Research at Perimeter Institute is supported in part by the Government of Canada through the Department of Innovation, Science and Economic Development Canada and by the Province of Ontario through the Ministry of Colleges and Universities. The work of DAG is funded in part by UKRI Stephen Hawking Fellowship EP/W005530/1 ``Quantum Emergence of an Expanding Universe'' and further supported by STFC consolidated grant ST/X000753/1. RCM is also supported in part by a Discovery Grant from the Natural Sciences and Engineering Research Council of Canada, and by funding from the BMO Financial Group. BS is supported by a CONICET PhD fellowship.

We made extensive use of Claude Code (Opus and Fable) and ChatGPT (various models in the GPT-6 family) at different stages of this project, including analytical calculations, numerical investigations, and manuscript preparation. 

\nocite{GMSZ:toappear}
\bibliographystyle{apsrev4-2}
\bibliography{references}

\begin{thebibliography}{56}
\bibitem [{Ano()}]{AnomNote}%
  \BibitemOpen
  \bibinfo {note} {We use $\langle T^m{}_m\rangle=(cW^2-aE_4)/(16\pi^2)$ where
  $W^2$ is the square of the Weyl tensor and $E_4$, the Euler density, in the
  scheme with no $\Box R$ term.}\BibitemShut {Stop}%
\end{thebibliography}
\clearpage

\section*{End Matter}
\label{em:start}

\noindent{\bf Local invariants on the homogeneous geometry:}
For equal spins, $\omega_1=\omega_2=\Omega$, the reduced spatial metric and KK gauge field appearing in the effective thermal action \eqref{eq:eft} in the uniform-temperature frame are
\begin{align} \label{em:reduced}
d\hat s^2={}&\frac{1}{x}\left[d\theta^2+
\sin^2\theta\cos^2\theta\,(d\phi_1-d\phi_2)^2\right]\nonumber\\
&\qquad\quad+\frac{\lambda}{x^2}
(\sin^2\theta\,d\phi_1+\cos^2\theta\,d\phi_2)^2,\\
A={}&-\frac{i\lambda\Omega}{x}
(\sin^2\theta\,d\phi_1+\cos^2\theta\,d\phi_2) = -i\sqrt{\lambda}\,\Omega\,n_i\,dx^i, \nonumber
\end{align}
where $x=1-\lambda\Omega^2$ and we have set $\mathfrak r=1$. With $n_i$, we denote the form dual to the unit vector $n^i$ along the Hopf fibre 
\begin{equation}
n^i\partial_i={x}/{\sqrt{\lambda}}\,
(\partial_{\phi_1}+\partial_{\phi_2}),
\end{equation}
\ie $n_i=\hat g_{ij}n^j$. The volume of this three-sphere geometry is $2\pi^2\sqrt{\lambda}/x^2$. Further, in three dimensions, we may write $f^i=\epsilon^{ijk}F_{jk}/2 =-2i\lambda\Omega\,n^i$ (with $\epsilon^{\theta\phi_1\phi_2}=+1/\sqrt{\det\hat g}$). This along with the identities
\begin{align}\label{em:tensors}
\hat R_{ij}&=(4x-2\lambda)\hat g_{ij}
+4(\lambda-x)n_i n_j,\nonumber\\
\hat\nabla_i n_j&=\sqrt\lambda\,\epsilon_{ijk}n^k \,,
\end{align}
determine all scalar contractions in the effective action.

In three dimensions the Riemann tensor is determined by the Ricci tensor. Since $\hat g_{ij}$ and $\epsilon_{ijk}$ are covariantly constant and the scalar coefficients are spatially uniform, any covariant derivatives act only on the factors of $n_i$. Each such derivative therefore introduces a factor of $\sqrt{\lambda}$, without introducing new tensor structures. Each curvature tensor counts as two derivatives, while each KK field strength and explicit covariant derivative counts as one. Parity and rotation reversal symmetry $\Omega\to-\Omega$ require even numbers of explicit derivatives and field strengths, respectively, so only even derivative orders contribute. Curvature tensors are linear in $x$ and $\lambda$, while pairs of field strengths and covariant derivatives supply factors of $t=\lambda(1-x)$ and $\lambda$, respectively. Thus, a scalar invariant at order $2q$ evaluates to a homogeneous degree-$q$ polynomial in $x$, $\lambda$ and $t$. Substituting for $t$, a generic monomial $x^i\lambda^jt^k$ with $i+j+k=q$ becomes

\begin{equation}
x^i\lambda^jt^k
=\sum_{l=0}^k(-1)^l\binom{k}{l}
\lambda^{j+k}x^{i+l}.
\end{equation}
Hence the resulting powers $n=j+k$ and $m=i+l$ satisfy $0\leq m,n\leq q$ and $m+n=q+l\geq q$. Hence, we arrive at the restricted polynomial structure in eq.~\eqref{eq:squashedpoly}. 

This triangular support allows for $(q+1)(q+2)/2$ monomials. To determine which combinations can arise from local invariants, it is convenient to introduce $\mathcal R=4x-\lambda$ and $\Delta=\lambda-x$, which characterize the trace and traceless parts of the reduced Ricci tensor, respectively,
\begin{equation}
\hat R=2\mathcal R,\qquad
\hat R_{ij}-\tfrac13\hat R\hat g_{ij}
=4\Delta\left(n_i n_j-\tfrac13\hat g_{ij}\right).
\end{equation}
In particular, $\Delta=0$ (\ie $\lambda=x$) corresponds to an isotropic reduced geometry. A basis for the polynomials generated by the local invariants at order $2q$, with $q\geq1$, is
\begin{align}\label{em:basis}
&\mathcal R^q,\quad
\mathcal R^{q-k}\Delta^k\quad(2\leq k\leq q),
\nonumber\\
&t^k x^j\lambda^{q-k-j}\quad
(1\leq k\leq q,\ 0\leq j\leq q-k).
\end{align}
The first line comprises the pure-curvature structures.
Powers of the Ricci scalar supply powers of $\mathcal R$, while traces of powers of the traceless Ricci tensor generate $\Delta^k$ for $k\geq2$. The structure $\mathcal R^{q-1}\Delta$ is absent because a scalar curvature invariant cannot depend linearly on the traceless anisotropy about an isotropic geometry. The second line comprises structures involving the KK field strength. Since $f^2=-4t$ and $\hat R_{ij}f^j=2\lambda f_i$, contractions of the form $(f^2)^{k-1}f^i(\hat R^j)_i{}^l f_l$, multiplied by appropriate powers of the Ricci scalar, generate all the indicated $t$-dependent monomials. Here $\hat R^j$ denotes a tensor power of the Ricci tensor, with $j=0$ the identity. Invariants involving covariant derivatives do not enlarge this polynomial basis.

Counting the $q$ pure-curvature structures and $q(q+1)/2$ KK-dependent structures, we obtain $q(q+3)/2$ independent polynomials, one fewer than the number of coefficients in eq.~\eqref{eq:squashedpoly}. The resulting linear constraint is
\begin{equation}\label{em:coeffrelation}
\sum_{n=0}^q\sum_{m=q-n}^q
(3n+q)b_{m,n;q}=0.
\end{equation}
At $q=0$, the only invariant is a constant and there is no constraint.

Eq.~\eqref{em:coeffrelation} is equivalent to eq.~\eqref{eq:squashedrel}. At the static round sphere, isotropy ensures that the volume-preserving part of an infinitesimal squashing does not contribute to the first variation, leaving only a uniform rescaling $\delta\mathfrak r/\mathfrak r=\delta\lambda/6$. An integrated invariant at order $2q$ scales as $\mathfrak r^{3-2q}$. Factoring out the explicit $\sqrt\lambda$ volume dependence then yields $\partial_\lambda T_q=-qT_q/3$ at $\lambda=x=1$. Since this relation follows from isotropy and scaling alone, it does not provide an independent test of locality. A more detailed explanation and explicit gravitational checks at $q=3,4,5$ are given in \cite{CBCSupplement}. Further analysis will appear in \cite{JyotNote}.
\smallskip

\noindent{\bf Constructing the unequal-spin expansion:}
We organize the high temperature expansion in powers of $\epsilon=\tilde\beta/(2\pi)$. In the flat-space limit, a constant rescaling of the bulk metric changes $K$ but leaves the boundary conformal class unchanged. Hence $K$ simply sets the overall length scale, and we conveniently choose $K=1/\epsilon$. Introducing a Gaussian normal coordinate $\varrho$ measuring proper distance from the Euclidean horizon, we define $y=\varrho^2/\epsilon^2$. The horizon is then at $y=0$, while the wall is located at $y=y_w(z)$, where $z=\sin^2\theta$. At leading order, $y_w=1$ and the geometry is locally that of a Rindler wedge boosted by the local boundary velocity.

At each subsequent order in $\epsilon^2$, the Einstein equations reduce to a system of linear radial equations for the new metric functions. Angular derivatives enter these evolution equations only through sources determined at lower orders, while the remaining angular constraint is verified independently. Regularity at the Euclidean horizon eliminates the singular homogeneous solutions. The remaining integration functions, together with a reparametrization of the angular coordinate $z$ and the displacement of the wall, are determined by requiring that the induced metric belong to the prescribed conformal class and that the mean curvature remain constant.

At order $\epsilon^{2n}$ with $n\geq1$, the regular metric functions are polynomials in $y$ of degree at most $2n$, except for the rotational-shift functions, whose degree is at most $2n-1$. Hence, rather than solving differential equations at each order, we can substitute a finite polynomial ansatz and determine its coefficients algebraically. Recall from eq.~\eqref{eq:flatZ} that the on-shell action in the flat space limit reduces to the boundary volume term,  and hence eq.~\eqref{eq:Qint} determines the partition function directly from the boundary Weyl factor. 

The first two corrections to the Weyl factor and the explicit polynomials $\tS_q$ through $q=5$ are given in~\cite{CBCSupplement}. At higher orders, the increasing algebraic complexity can be managed by evaluating the recursion in exact rational arithmetic at rational values of the angular parameters and reconstructing the resulting polynomial. We employed this strategy at $q=5$, verifying the reconstruction at additional angular parameters. 
\smallskip

\noindent{\bf Exact equal-spin solution:}
The rotating KK black hole with a squashed horizon~\cite{Ishihara:2005dp,Wang:2006nw} is a solution of five-dimensional Einstein equations (with $\Lambda=0)$ that generalizes the equal-spin Myers-Perry black hole \cite{Myers:1986un}. Its spatial geometry is asymptotically locally flat, but the Hopf fibre on the $S^3$ approaches a finite size at infinity. The additional parameter controlling the squashing, together with the two horizon radii and the wall position, allows us to independently specify all four boundary data $(\tilde\beta,\Omega,\lambda,K)$. The Euclidean metric is \cite{Ishihara:2005dp,Wang:2006nw}
\begin{align}\label{em:metric}
ds^2={}&
\frac{\Delta_\rho}{\rho^4H}\,d\tau^2
+\frac{\rho^4k^2}{\Delta_\rho}\,d\rho^2
+\frac{\rho^2k}{4}
\left(d\vartheta^2+\sin^2\vartheta\,d\varphi^2\right)
\nonumber\\
&\qquad+\rho^2H\left(
d\chi+\frac12\cos\vartheta\,d\varphi
+iW\,d\tau\right)^2,
\end{align}
where
\begin{align}\label{em:metricfunctions}
\Delta_\rho&=(\rho^2-\rho_+^2)(\rho^2-\rho_-^2),&
H&=1+\rho_+^2\rho_-^2/\rho^4,\\
W&=\frac{\rho_+\rho_-\sqrt{\rho_+^2+\rho_-^2}}
{\rho^4+\rho_+^2\rho_-^2},&
k&=\frac{(\rho_\infty^2-\rho_+^2)(\rho_\infty^2-\rho_-^2)}
{(\rho_\infty^2-\rho^2)^2}. \nonumber
\end{align}
The parameters $\rho_\pm$ are horizon radii, $\rho_\infty$ controls the squashing and sets the asymptotic region ($\rho\to\rho_{\infty}$), and the wall is at $\rho=\rho_w$.
The Myers-Perry limit is $\rho_\infty\to\infty$. The angular coordinates are related to those in eq.~\eqref{eq:class} by $\vartheta=2\theta$, $\varphi=\phi_2-\phi_1$ and $\chi=(\phi_1+\phi_2)/2$, with $\chi$ parametrizing the Hopf fibre.

Regularity at the outer horizon fixes the bulk period $\beta_{\rm bulk}=2\pi/\kappa_H$, where
\begin{align}
\kappa_H=\frac{(\rho_+^2-\rho_-^2)(\rho_\infty^2-\rho_+^2)}
{\rho^2_+(\rho_\infty^2-\rho_-^2)\sqrt{\rho_+^2+\rho_-^2}}.
\end{align}
We shift the angular coordinates to eliminate the mixed time-angular components of the induced metric at the wall, and rescale Euclidean time to match the boundary representative in eq.~\eqref{eq:class} with $\mathfrak r=1$. This yields
\begin{align}\label{em:boundarymap}
\alpha^2&=\frac{\Delta_{\rho,w}}{\rho_w^6H_wk_w},&
\tilde\beta&=\alpha\beta_{\rm bulk},\nonumber\\
\Omega&=\frac{W_+-W_w}{\alpha},&
\lambda&=\frac{H_w}{k_w},\qquad
e^{2\boldsymbol\omega}=\rho_w^2k_w,\nonumber\\
K&=\left.\frac{\partial_\rho(\rho k\sqrt{\Delta_\rho})}
{\rho^3k^2}\right|_{\rho_w}.&&
\end{align}
The subscript $w$ indicates the expressions are evaluated at the wall, while $W_+$ is evaluated at the horizon. These algebraic relations, equivalently the dimensionless map in \cite{CBCSupplement}, determine the Weyl factor and hence eq.~\eqref{eq:pN}. Their algebraic character is the basis of the absence of a $\tilde\beta\ln\tilde\beta$ term. 

Upon KK reduction along the Hopf fibre, this rotating five-dimensional black hole becomes a static dyonic black hole in four-dimensional Einstein-Maxwell-dilaton gravity.  Writing the KK ansatz as
\begin{equation}
ds_5^2=e^{-\Phi}ds_{4,E}^2
+e^{2\Phi}(d\chi+A)^2,
\end{equation}
we see the magnetic charge originates from the Hopf fibration, while the electric charge arises from rotation. This reduced theory admits the electromagnetic duality,
\begin{equation}
g_E\to g_E,\qquad
\Phi\to-\Phi,\qquad
F\to i\,e^{3\Phi}\star_4 F.
\end{equation}
We are presenting this in Euclidean signature, where the factor of $i$ accounts for $\star_4^2=+1$ on two-forms. Uplifting the dual configuration yields another locally Ricci-flat five-dimensional geometry, with the dilaton reversed and the electric and magnetic sectors interchanged. The periodicity of the dual KK fibre is chosen to recover the standard Hopf fibration. This dual description is useful in following the high temperature branch beyond the parameter range of the original KK black hole. In our thermodynamic calculations, we follow the thermodynamically dominant branch connected to the large static black hole, passing to the electromagnetically dual solution when the boundary data lie beyond the parameter range of the original KK black hole. We discuss the full phase diagram in~\cite{GMSZ:toappear}.

\ifincludesupplement
\onecolumngrid
\clearpage
\setcounter{section}{0}
\setcounter{subsection}{0}
\setcounter{equation}{0}
\renewcommand{\theequation}{S\arabic{equation}}
\renewcommand{\thesection}{S\Roman{section}}
\renewcommand{\thesubsection}{\thesection.\Alph{subsection}}
\renewcommand{\theHequation}{supp.\arabic{equation}}
\renewcommand{\theHsection}{supp.\arabic{section}}
\renewcommand{\theHsubsection}{supp.\arabic{section}.\arabic{subsection}}
\begin{center}
{\large\bfseries Supplemental Material}\\[5pt]
{\bfseries Rotating conformal boundaries in gravity: locality and vanishing Weyl anomalies}\\[5pt]
Dami\'an A. Galante, Robert C. Myers, Bruno Sivilotti, and Themistocles Zikopoulos
\end{center}
\noindent Equation numbers in this supplement carry the prefix S. References are listed in the Letter.
\medskip

\section{Partition functions and anomalous Weyl transformations}
\label{sm:conventions}

For a CFT on the round three-sphere, the thermal partition function is conventionally defined by the trace
\begin{equation}
Z^{\rm trace}=\mathrm{Tr}\, e^{-\tilde\beta(D-\omega_1J_1-\omega_2J_2)},
\end{equation}
where $D$ is the dilatation operator and $J_i$ are the angular momenta associated with the two commuting Killing vectors $\partial_{\phi_i}$ -- see eq.~\eqref{eq:class} with $\lambda=1$. If the three-sphere was embedded in ${\mathbb{R}}^4$, the $J_i$ would generate rotations in the two orthogonal planes.

In this section, we temporarily denote the thermal partition function evaluated by the Euclidean path integral by $Z^{\rm path}$, \ie the quantity called $Z$ in the main text. A key difference between the two approaches is that $D$ assigns zero energy to the vacuum state while the Euclidean path integral uses the Hamiltonian on the cylinder, which includes the Casimir energy. Hence the two partition functions differ by a shift in the vacuum energy,
\begin{equation}\label{sm:tracepath}
\ln Z^{\rm path}=\ln Z^{\rm trace}-\tilde\beta\,\mathcal E_{\rm Casimir},
\end{equation}
where $\mathcal E_{\rm Casimir}=\mathfrak r E_{\rm Casimir}$ is the dimensionless Casimir energy. Recall that on the round three-sphere, $\mathcal E_{\rm Casimir}=3a/4$ in our anomaly convention.

To understand how this shift modifies the coefficients in the high temperature expansion in eq.~\eqref{eq:lnZ}, we write
\begin{equation}
-\tilde\beta\,\mathcal E_{\rm Casimir} =-\frac{1}{\tilde\beta^3x_1x_2} \left(\tilde\beta^4x_1x_2\, \mathcal E_{\rm Casimir}\right).
\end{equation}
Thus, the vacuum energy shift modifies only the coefficient $a_{1,1;0}$,
\begin{equation}\label{sm:Casimircoefficient}
a^{\rm path}_{1,1;0} =a^{\rm trace}_{1,1;0}+\mathcal E_{\rm Casimir} =a^{\rm trace}_{1,1;0}+\frac{3a}{4}.
\end{equation}
Consequently, the locality relation derived in~\cite{Advant:2026} which involves this coefficient becomes
\begin{align}\label{sm:basicrelation}
\frac{q(q-1)}{6}\,a^{\rm path}_{0,0;q} +(q-1)\,a^{\rm path}_{1,0;q-1}+a^{\rm path}_{2,0;q-2}+a^{\rm path}_{1,1;q-2}=\frac{a}{12}\,\delta_{q,2},\qquad q\geq2,
\end{align}
as already presented in eq.~\eqref{eq:rel} of the Letter. In the original conventions of \cite{Advant:2026} where the coefficients are defined for $Z^{\rm trace}$, the right-hand side would be $-2a\,\delta_{q,2}/3$.

The vacuum energy shift should be distinguished from the anomalous contribution arising from the Weyl transformation to the uniform-temperature conformal frame, which relates $Z^{\rm path}$ and $Z^{\rm rot}$. For the rotating round sphere, this contribution is given in eq.~\eqref{eq:shift}. For equal spins on the squashed sphere, the squared norm of the thermal Killing vector, $x=1-\lambda\Omega^2$, is spatially constant, and the representative with local inverse temperature uniformly equal to $\tilde\beta$ is $[h]^{\rm rot}=x^{-1}[h]$, with $[h]$ defined in eq.~\eqref{eq:class}. On the original four-dimensional geometry, the relevant curvature invariants and volume are
\begin{equation}\label{sm:BergerWeyl}
E_4=0,\qquad
W^2=\frac{64}{3\mathfrak r^4}(\lambda-1)^2,
\qquad
\operatorname{Vol}([h])
=2\pi^2\mathfrak r^4\tilde\beta\sqrt{\lambda}.
\end{equation}
Hence the anomalous contribution coming from this constant rescaling is
\begin{equation}\label{sm:equalWeyl}
\ln Z^{\rm path}-\ln Z^{\rm rot}
=\frac{4c}{3}\,\sqrt{\lambda}\,(\lambda-1)^2\,
\tilde\beta\ln x\,.
\end{equation}
Moreover, on the squashed sphere, $\ln Z^{\rm rot}$ itself receives an anomalous logarithmic correction. This follows from the constant Weyl rescaling relating the uniform-temperature frame, in which the thermal circle has length $\tilde{\beta}$, to the frame in which it has unit length.
\begin{align}
    \lnZ^{\text{rot}}\supset \frac{4c}{3}\,\sqrt{\lambda}\,(\lambda-1)^2\,
\tilde\beta\ln \tilde{\beta}^2.
\end{align}
To take this term into account in the thermal effective action eq.~\eqref{eq:eft} and match the Weyl anomaly, one needs to add the following term to the temperature expansion \cite{Benjamin:2023qsc}
\begin{equation}
    \left.\ln Z^{\rm rot}\right|_{\rm anom}
    = \frac{c}{16\pi^2}\tilde{\beta}\ln\tilde{\beta}
    \int d^3y\,\sqrt{\hat{g}}\,W_{\text{rot}}^2,
\end{equation}
where $W_{\rm rot}^2$ is the squared four-dimensional Weyl tensor evaluated in the uniform-temperature frame. Combining these two contributions yields eq.~\eqref{eq:clog}.

Unlike on the round sphere, the Casimir energy on the squashed sphere is not fixed by the Weyl anomaly coefficients alone~\cite{Assel:2015nca}. For example, adding the finite local counterterm 
\begin{equation}
I_{\rm ct}=\frac{\gamma}{16\pi^2}
\int d^4x\sqrt{h}\,W^2
\end{equation}
to the four-dimensional action shifts the dimensionless Casimir energy by
\begin{equation}
\delta\mathcal E_{\rm Casimir}
=\frac{8\gamma}{3}\,\sqrt{\lambda}\,(\lambda-1)^2,
\end{equation}
without a modification of either $a$ or $c$. Choosing a renormalization scheme with $\gamma=0$ removes this ambiguity, but unlike on the round sphere, the Casimir energy may still depend on CFT data beyond the Weyl anomaly coefficients \cite{Assel:2015nca}. Hence the coefficients $b^{\rm trace}_{2,n;2}$, which reduce to $a^{\rm trace}_{1,1;0}$ on the round sphere, are ambiguous with squashing. However, working directly with the Euclidean path integral definition of the partition function avoids this ambiguity and the need to determine the Casimir energy. In any case, the vacuum energy shift, including its scheme-dependent contribution, is linear in $\tilde\beta$ and hence does not affect the logarithmic term used to extract $c$.

\section{Higher-order locality relations on the round sphere}
\label{sm:roundrelations}

Recall that at order $q$ in the high temperature expansion, locality imposes $\lfloor q^2/12+q/6+1/3\rfloor$ independent linear relations among the coefficients on the round sphere~\cite{Advant:2026,Advant:2026zft}. Thus, beginning at $q=4$, additional relations arise beyond those in eq.~\eqref{eq:rel}. Here we present these additional constraints for $q=4$ and 5. Later, we use them to test our gravitational results. To simplify the notation at fixed $q$, we write $a_{mn}=a_{m,n;q-m-n}$, with $a_{mn}=a_{nm}$.

At $q=4$, there is one additional linear relation independent of eq.~\eqref{eq:rel}, 
\begin{align}
-a_{00}+a_{11}+4a_{20}+6a_{21}+3a_{22} +9a_{30}+12a_{31}+15a_{40}=0.
\label{sm:rel4}
\end{align}
At $q=5$, a basis for the constraints is
\begin{align}
R_1={}&a_{00}-3a_{11}-12a_{21}-15a_{22}+6a_{30}-12a_{31}-48a_{32}+21a_{40}+48a_{50}=0,\nonumber\\
R_2={}&a_{10}+3a_{11}+11a_{21}+14a_{22}-6a_{30}+11a_{31}+45a_{32}-20a_{40}-45a_{50}=0,\nonumber\\
R_3={}&a_{20}-a_{11}-4a_{21}-6a_{22}+4a_{30}-4a_{31}-20a_{32}+10a_{40}+20a_{50}=0.
\label{sm:rel5}
\end{align}
The left-hand side of eq.~\eqref{eq:rel} at $q=5$ equals $\tfrac{10}{3}R_1+4R_2+R_3$. These relations may be derived from the cyclic sum rule for $\ln Z^{\rm rot}/\tilde\beta$ under cyclic permutations of $(\tilde\beta,\tilde\beta\omega_1,\tilde\beta\omega_2)$~\cite{Advant:2026zft}.

\section{Equal-spin boundary data and higher-order coefficients}
\label{sm:equalspin}

Recall that the equal-spin saddles are constructed using the rotating KK black hole with a squashed horizon \cite{Ishihara:2005dp,Wang:2006nw}, whose metric and geometric parameters are given in eqs.~\eqref{em:metric} and \eqref{em:metricfunctions} of the End Matter. Here we express the boundary data in terms of dimensionless ratios of the bulk parameters and present the higher-order coefficients in the high temperature expansion.

The exact solution has parameters $(\rho_+,\rho_-,\rho_\infty,\rho_w)$, where $\rho_w$ is the wall position. Let us introduce
\begin{equation}
u=\frac{\rho_+^2}{\rho_w^2},\qquad
v=\frac{\rho_-^2}{\rho_w^2},\qquad
s=\frac{\rho_w^2}{\rho_\infty^2}.
\label{sm:uvs}
\end{equation}
After choosing $\mathfrak r=1$, the boundary data obey the following relations, 
\begin{align}
\lambda&=\frac{(1+uv)(1-s)^2}{(1-us)(1-vs)},\nonumber\\
x=1-\lambda\Omega^2&=\frac{(1+uv)(u^2-v)}{u(u+v)(1-v)},\nonumber\\
\frac{\tilde\beta^2}{4\pi^2}&=\frac{u^2(1-s)^2(u+v)(1-u)(1-v)(1-vs)}{(u-v)^2(1+uv)(1-us)^3},\nonumber\\
K e^{\boldsymbol\omega}&=\frac{3-2u-2v+uv+s(1-2u-2v+3uv)}{\sqrt{(1-u)(1-v)(1-us)(1-vs)}}.
\label{sm:dictionary}
\end{align}
The first three equations determine $(u,v,s)$ in terms of $(\tilde\beta,\Omega,\lambda)$, and the last fixes the Weyl factor. The relation
\begin{equation}
\frac{\tilde\beta}{2\pi}\,\Omega=\frac{\sqrt{uv}(1-u^2)(1-vs)}{(u-v)(1+uv)(1-us)}
\label{sm:betaspin}
\end{equation}
determines the sign of $\Omega$ for a given choice of the square-root branch. Throughout the analysis, we follow the thermodynamically dominant saddles. In the static limit ($x\to1$) this is the usual large static (squashed) black hole. While changing the thermodynamic parameters, we use the electromagnetic dual solution described in the End Matter when required. The algebraic expressions above are straightforwardly continued to that branch. We discuss the relation between these two solutions and their thermodynamic phase structure in \cite{GMSZ:toappear}.

Since the cosmological constant vanishes in this analysis, the gravitational partition function is given by the boundary term,
\begin{equation}
\ln\Zg=\frac{K\operatorname{Vol}(\partial M)}{32\pi G_N}=-\frac{\pi^5\sqrt\lambda}{G_NK^3\tilde\beta^3x^2}
\sum_{q\geq0}\tilde\beta^{2q}\tT_q(\lambda,x).
\label{sm:pexpansion}
\end{equation}
In addition to the lower-order coefficients in the Letter (see eq.~\eqref{eq:p12}), the next three are
\begin{align}
\tT_3={}&\frac1{4^5\pi^6}\big[31\lambda^3+\lambda^2(37\lambda-200)x+\lambda(21\lambda^2-208\lambda+544)x^2\nonumber\\
&\hspace{28mm}+(7\lambda^3-104\lambda^2+544\lambda-1024)x^3\big],\nonumber\\
\tT_4={}&-\frac1{4^8\pi^8}\big[1171\lambda^4+4\lambda^3(399\lambda-1984)x+2\lambda^2(525\lambda^2-4736\lambda+11072)x^2\nonumber\\
&\hspace{16mm}+4\lambda(107\lambda^3-1344\lambda^2+5696\lambda-8192)x^3\nonumber\\
&\hspace{16mm}+(107\lambda^4-1792\lambda^3+11392\lambda^2-32768\lambda+36352)x^4\big],
\label{sm:p4}\\
\tT_5={}&\frac{1}{4^9\pi^{10}}\big[3345\lambda^5+\lambda^4(5253\lambda-25000)x +\lambda^3(4026\lambda^2-35104\lambda+78816)x^2 \nonumber\\
&\qquad\qquad+\lambda^2(1962\lambda^3-23792\lambda^2+97440\lambda-135680)x^3 \nonumber\\
&\qquad\qquad+\lambda(645\lambda^4-9888\lambda^3+56736\lambda^2-144384\lambda+137472)x^4 \nonumber\\
&\qquad\qquad+(129\lambda^5-2472\lambda^4+18912\lambda^3-72192\lambda^2+137472\lambda-104448)x^5\big]. \nonumber
\end{align}
Hence, all the gravitational polynomials through $q=5$ obey the triangular support condition $0\leq m,n\leq q$ and $m+n\geq q$ for the monomial $\lambda^n x^m$, as presented in eq.~\eqref{eq:squashedpoly}. This restricted polynomial dependence on $\lambda$ and $x$ provides a non-trivial test of locality across the entire family of homogeneous geometries.

\section{Polynomial structures on the homogeneous squashed sphere}
\label{sm:squashedinvariants}

In the End Matter, we derived a general basis for the polynomials generated by local invariants on the squashed sphere with equal spins. Here we give explicit examples at higher derivative orders and verify the resulting constraints on the gravitational coefficients $\tT_q$ through $q=5$.

To evaluate the local invariants on the homogeneous squashed sphere, we use the reduced metric and KK gauge field in eq.~\eqref{em:reduced} of the End Matter. As above, we introduce $\mathcal R=4x-\lambda$ and $\Delta=\lambda-x$, which characterize the trace and traceless parts of the reduced Ricci tensor, respectively, and $t=\lambda(1-x)$, which characterizes the magnitude of the KK field strength. From eq.~\eqref{em:tensors}, the reduced Ricci tensor has eigenvalues $(4x-2\lambda,4x-2\lambda,2\lambda)$, with the last eigenvalue corresponding to the Hopf-fibre direction. Introducing the vector dual to the KK field strength, $f^i=\tfrac12\epsilon^{ijk}F_{jk}$, which is aligned with the Hopf fibre, we obtain
\begin{equation}\label{sm:buildingblocks}
\hat R=2\mathcal R,\qquad f^2=-4t,\qquad
\hat R_{ij}f^j=2\lambda f_i,\qquad
\hat\nabla_i f_j=\sqrt{\lambda}\,\epsilon_{ijk}f^k,\qquad \hat\nabla_k\hat{R}_{ij}=\sqrt{\lambda}\left(\epsilon_{kil}\,\hat{R}^l\,_j+\epsilon_{kjl}\,\hat{R}^l\,_i\right).
\end{equation}
Here we use the orientation $\epsilon_{\theta\phi_1\phi_2}=+\sqrt{\det\hat g}$ used in the End Matter. These identities greatly simplify the evaluation of the local invariants and allow us to construct explicit examples of the polynomial basis in eq.~\eqref{em:basis}. Throughout, we restrict our attention to parity-even local terms, of which only those invariant under spin reversal $\Omega\to-\Omega$ contribute, treating anomalous logarithmic contributions separately.

The identities in eq.~\eqref{sm:buildingblocks} ensure that, for this homogeneous background, invariants involving covariant derivatives generate no additional polynomial structures beyond those obtained from algebraic contractions of $\hat R_{ij}$ and $f^i$. Further, in three dimensions, all cyclic contractions of even powers of the KK field strength reduce to powers of $F^2=F_{ij}F^{ij}$,
\begin{equation}
\operatorname{tr}F^{2k} =\frac{(-1)^k}{2^{k-1}}(F_{ij}F^{ij})^k.
\label{sm:Fidentities}
\end{equation}
Hence these contractions introduce no additional independent invariants.

At six derivatives, a set spanning the evaluated structures containing $F$ is
\begin{equation}
\hat R^2f^2,\quad \hat R\hat R_{ij}f^if^j,\quad \hat R_{ik}\hat R^k{}_j f^if^j,\quad \hat R(f^2)^2,\quad \hat R_{ij}f^if^jf^2,\quad (f^2)^3.
\label{sm:sixinvariants}
\end{equation}
Their values are, respectively, $-16t\mathcal R^2$, $-16t\lambda\mathcal R$, $-16t\lambda^2$, $32t^2\mathcal R$, $32t^2\lambda$, and $-64t^3$. Together with the three curvature structures \begin{align}
    \hat{R}^3=8\mathcal{R}^3,\qquad\hat{R}\hat{R}_{ij}\hat{R}^{ij}=\frac{8}{3}\mathcal{R}^3+\frac{64}{3}\mathcal{R}\Delta^2,\qquad \hat{R}_{ij}\hat{R}^j\,_k\hat{R}^{ki}=\frac{8}{9}\mathcal{R}^3+\frac{64}{3}\mathcal{R}\Delta^2+\frac{128}{9}\Delta^3
\end{align}
they span
\begin{equation}
\mathcal R^3,\quad \mathcal R\Delta^2,\quad \Delta^3,\quad tx^2,\quad t\lambda x,\quad t\lambda^2,\quad t^2x,\quad t^2\lambda,\quad t^3.
\label{sm:basis3}
\end{equation}
These structures form a basis for the independent polynomial contributions obtained by evaluating local invariants on our homogeneous geometry. Different invariants in the general thermal effective action may coincide or vanish when evaluated on this particular geometry.

At eight derivatives, the corresponding evaluated basis is
\begin{align}
&\mathcal R^4,\quad\mathcal R^2\Delta^2,\quad \mathcal R\Delta^3,\quad\Delta^4,\nonumber\\
&tx^3,\quad t\lambda x^2,\quad t\lambda^2x,\quad t\lambda^3,\quad t^2x^2,\quad t^2\lambda x,\quad t^2\lambda^2,\quad t^3x,\quad t^3\lambda,\quad t^4.
\label{sm:basis4}
\end{align}
At ten derivatives, the corresponding evaluated basis is
\begin{align}
&\mathcal R^5,\quad \mathcal R^3\Delta^2,\quad \mathcal R^2\Delta^3,\quad \mathcal R\Delta^4,\quad \Delta^5, \nonumber\\
&t x^4,\quad t\lambda x^3,\quad t\lambda^2 x^2,\quad t\lambda^3 x,\quad t\lambda^4, \quad t^2 x^3,\quad t^2\lambda x^2,\quad t^2\lambda^2 x,\quad t^2\lambda^3, \nonumber\\
&t^3 x^2,\quad t^3\lambda x,\quad t^3\lambda^2, \quad t^4 x,\quad t^4\lambda,\quad t^5 .
\label{sm:basis5}
\end{align}

\section{Testing the squashed-sphere constraint}
\label{sm:TestSquash}

We now examine the constraint \eqref{eq:squashedrel} on the coefficients of $T_q(\lambda,x)$ and verify explicitly that it is satisfied by our gravitational results at successive orders in the high temperature expansion.

Substituting the expressions given above for $\mathcal R$, $\Delta$ and $t$ into the bases \eqref{sm:basis3}, \eqref{sm:basis4} and \eqref{sm:basis5} yields nine, fourteen and twenty linearly independent polynomials in $x$ and $\lambda$, respectively. Since the restricted polynomial expansion \eqref{eq:squashedpoly} (\ie with $m+n\ge q$) contains ten, fifteen and twenty-one possible monomials at these orders, there is precisely one linear constraint among the coefficients at each order. This single relation for general $q\ge1$ may be written as in eq.~\eqref{eq:squashedrel},
\begin{equation}
\left.(3\partial_\lambda+q)T_q(\lambda,x)\right|_{\lambda=x=1}=0.
\label{sm:squashedrelation}
\end{equation}

To verify the linear constraint at $q=3$, we set $x=1$ in the gravitational polynomial $\tT_3$. Then the coefficients of $\lambda^n$ in $-1024\pi^6\tT_3(\lambda,1)$ are $(1024,-1088,512,-96)$ for $n=0,1,2,3$, respectively. Weighting these coefficients by $(3n+q)$ as prescribed by eq.~\eqref{em:coeffrelation}, we find
\begin{equation}
1024-2(1088)+3(512)-4(96)=0.
\label{sm:p3check}
\end{equation}
For $q=4$, the coefficients of successive powers of $\lambda$ in $-65536\pi^8\tT_4(\lambda,1)$ are $(36352,-65536,56320,-24576,4352)$, and the constraint becomes
\begin{equation}
4(36352)-7(65536)+10(56320)-13(24576)+16(4352)=0.
\label{sm:p4check}
\end{equation}
For $q=5$, the coefficients of successive powers of $\lambda$ in $-262144\pi^{10}\tT_5(\lambda,1)$ are $(104448,-274944,352256,-251904,96256,-15360)$, and the constraint becomes
\begin{equation}
5(104448)-8(274944)+11(352256)-14(251904)+17(96256)-20(15360)=0.
\label{sm:p5check}
\end{equation}

As noted in the End Matter, the linear relation \eqref{sm:squashedrelation} follows solely from isotropy and scaling at the static round sphere and hence does not provide an independent test of locality. To elaborate on this point, we present a simple geometric interpretation of the constraint. 

Consider an infinitesimal squashing of the static round three-sphere, $\lambda=1+\delta\lambda$ with $x=1$. The corresponding metric variation can be decomposed into a trace part, describing a uniform rescaling of the sphere, and a traceless part, describing a volume-preserving deformation of its shape.
At the round sphere, rotational symmetry requires the response to a metric variation to be proportional to the metric itself. Hence the traceless deformation does not contribute to the first variation of the partition function.

Since the volume of the squashed sphere is proportional to $\mathfrak r^3\sqrt{\lambda}$, the fractional change in volume is $\delta V/V=\delta\lambda/2$.
The scale-changing part of the squashing is therefore equivalent to a uniform rescaling of the round sphere with $\delta\mathfrak r/\mathfrak r=\delta\lambda/6$. Now an integrated invariant at derivative order $2q$ scales as $\mathfrak r^{3-2q}$: the volume contributes three powers of the radius, while the derivatives contribute $2q$ inverse powers. Consequently,
\begin{equation}
\left.\partial_\lambda(\sqrt{\lambda}\,T_q) \right|_{\lambda=x=1} =\frac{3-2q}{6}\,T_q(1,1).
\end{equation}
Separating the contribution from the explicit volume factor $\sqrt{\lambda}$ then gives
\begin{equation}
\left.\partial_\lambda T_q\right|_{\lambda=x=1} =-\frac{q}{3}\,T_q(1,1),
\end{equation}
which reproduces eq.~\eqref{eq:squashedrel} or \eqref{sm:squashedrelation}. Since this linear relation follows from rotational symmetry and scaling alone, it does not provide an independent test of locality. Indeed, this constraint could equally well be satisfied by a non-local CFT, provided its partition function exhibits the same symmetry and scaling properties. However, for the squashed sphere, the non-trivial test of locality lies in the restricted polynomial dependence of $T_q$ on $x$ and $\lambda$ away from the static round sphere.

\section{Unequal-spin expansion and higher-order polynomials}
\label{sm:unequalspin}

Here we provide further details of the high temperature construction of unequal-spin saddles on the round sphere, outlined in the End Matter. In particular, we present the subleading corrections to the boundary Weyl factor and the resulting coefficients $\tS_q$, which allow us to test the higher-order locality relations given above. The further details of this analysis will be presented in~\cite{GMSZ:toappear}.

On the round sphere, we define $z=\sin^2\theta$ and $\epsilon=\tilde\beta/(2\pi)$, as in the End Matter.  As described there, we introduce Gaussian normal coordinates, with $\varrho$ measuring the proper distance from the Euclidean horizon. Choosing units with $K=1/\epsilon$, we define the rescaled radial coordinate $y=\varrho^2/\epsilon^2$. The horizon lies at $y=0$, while the position of the wall, $y=y_w(z)$, is determined by the CBCs. At each order in $\epsilon^2$, the Einstein equations reduce to linear ordinary differential equations in $y$, with angular derivatives entering only through sources constructed from the lower-order solutions. Regularity at the Euclidean horizon eliminates the singular homogeneous solutions. The remaining integration functions, together with the position of the wall and the identification of the bulk angular coordinate $z$ with the boundary one, are determined by requiring that the induced metric belongs to the prescribed conformal class and that the mean curvature is constant
with $K=1/\epsilon$.

At order $\epsilon^{2n}$ with $n\geq1$, the regular radial functions have degree at most $2n$ in $y$, except for the rotational-shift functions, whose degree is at most $2n-1$. These bounds permit a finite algebraic ansatz at each order. Restoring the dependence on $K$, one can write
\begin{equation}
e^{2\boldsymbol\omega} =\left(\frac{2\pi}{K\tilde\beta}\right)^2\mathcal P(z),
\qquad \mathcal P(z)=\sum_{n\geq0}\epsilon^{2n}\,\mathcal P^{(n)}(z)\,.
\label{sm:Pdef}
\end{equation}
Defining $V^2=zx_1+(1-z)x_2$, the first few terms are
\begin{align}
\mathcal P^{(0)}&=\frac1{V^2},\nonumber\\
\mathcal P^{(1)}&=
\frac{19\,x_1x_2-[1+6\,(x_1+x_2)]V^2}{2V^4},
\nonumber\\
\mathcal P^{(2)}&=
\frac{1}{16V^6}\Big[
4327\,x_1^2x_2^2
-2\,x_1x_2[1434\,(x_1+x_2)+25]V^2
+[48\,(x_1+x_2)^2+1284\,x_1x_2
+12\,(x_1+x_2)+7]V^4
\Big].
\label{sm:P012}
\end{align}
Now, the boundary action gives
\begin{equation}
\sum_{q\geq0}\tilde\beta^{2q}\tS_q
=-x_1x_2\int_0^1 dz\,\mathcal P(z)^2.
\label{sm:Qintegral}
\end{equation}
Using $\epsilon^2=\tilde\beta^2/(4\pi^2)$, we extract the coefficient of $\tilde\beta^{2q}$ to find 
\begin{equation}
\tS_q=-\frac{x_1x_2}{(4\pi^2)^q}
\int_0^1 dz\,\sum_{n=0}^q\mathcal P^{(n)}\mathcal P^{(q-n)}.
\end{equation}
The resulting polynomials include $\tS_0=-1$ and 
\begin{align}
\tS_1={}&\tfrac{1}{8\pi^2}
\big[2-7\,(x_1+x_2)\big],\nonumber\\
\tS_2={}&\tfrac1{128\,\pi^4}\, \big[-9+27\,(x_1+x_2)-141\,(x_1^2+x_2^2)
+117\,x_1x_2\big],\nonumber\\
\tS_3={}&\tfrac1{(4\pi)^6}
\big[124-326\,(x_1+x_2)+900\,(x_1^2+x_2^2)
-372\,x_1x_2
-8649\,(x_1^3+x_2^3)+7495\,x_1x_2(x_1+x_2)\big],
\label{sm:Q123}\\
\tS_4={}&\tfrac1{5\,(4\pi)^8}
\big[-5855+15850\,(x_1+x_2)-32770\,(x_1^2+x_2^2)
-3070\,x_1x_2\nonumber\\
&\hspace{8mm}
+109635\,(x_1^3+x_2^3)-72305\,x_1x_2(x_1+x_2)
-2128223\,(x_1^4+x_2^4)
+3154797\,x_1x_2(x_1^2+x_2^2)
-2119603\,x_1^2x_2^2\big], \nonumber\\
\tS_5={}&\tfrac{2}{5\,(4\pi)^{10}}
\big[33450-98735\,(x_1+x_2)+193940\,(x_1^2+x_2^2)+89500\,x_1x_2-492575\,(x_1^3+x_2^3)\nonumber\\
&\hspace{10mm}+192225\,x_1x_2(x_1+x_2)
+2006678\,(x_1^4+x_2^4)-2524402\,x_1x_2(x_1^2+x_2^2)
+1441258\,x_1^2x_2^2\nonumber\\
&\hspace{10mm}
-80619031\,(x_1^5+x_2^5)+160180963\,x_1x_2(x_1^3+x_2^3)
-79674927\,x_1^2x_2^2(x_1+x_2)\big].\nonumber
\label{sm:Q5}
\end{align}
Comparing to eqs.~\eqref{eq:p12} and \eqref{sm:p4}, it is straightforward to see that these explicit expressions obey $\tS_q(x,x)=\tT_q(1,x)$. Substituting the coefficients of $\tS_2$, $\tS_3$ and $\tS_4$ into the locality relations, we find that eq.~\eqref{eq:rel} is satisfied exactly at both $q=2,3,4$, as is the additional relation \eqref{sm:rel4} at $q=4$. We extended the calculation to order $\tilde\beta^{10}$ by solving the recursion using exact rational arithmetic at a set of rational values of the angular parameters. These results were used to reconstruct the symmetric polynomial $\tS_5$, which was then verified against direct evaluations at additional angular parameters not used in the reconstruction. The three relations in eq.~\eqref{sm:rel5} vanish for this result.

\section*{Non-zero cosmological constant}
\label{sm:extensions}

The perturbative construction of unequal-spin saddles extends beyond Ricci-flat gravity. Here we present some explicit results for non-zero cosmological constant, providing further tests of the local thermal effective action. Define
\begin{equation}
\kappa=-\frac{\Lambda}{6K^2}=\pm\frac{1}{(K\ell)^2}\,,
\end{equation}
with the upper sign for $\Lambda<0$. On shell $R-2\Lambda=4\Lambda/3$, and so the action now has a non-vanishing bulk term besides the boundary term of eq.~\eqref{eq:flatZ}. The gravitational partition function thus reads
\begin{align}
    \ln Z_{\rm grav}=\frac{K\,{\rm Vol}(\partial M)}{32\pi G_N}+\frac{\Lambda\,{\rm Vol}(M)}{12\pi G_N}.
\end{align}
We keep the normalization of eq.~\eqref{eq:Qexp},
\begin{equation}
\ln Z_{\rm grav}=-\frac{\pi^5}{G_NK^3\tilde\beta^3x_1x_2}\sum_{q\ge0}\tilde\beta^{2q}\,
\tS_q(x_1,x_2;\kappa)\,,\qquad
\tS_q=\sum_{j\ge0}\tS_q^{(j)}\kappa^j .
\end{equation}
We then expand about the same boosted Rindler wedge as for $\Lambda=0$, counting $\kappa$ as order $\tilde\beta^2$, \ie $\kappa=\sigma\,\epsilon^2$ with $\sigma$ a bookkeeping constant. The recursion described for the unequal-spin case with $\Lambda=0$ is then unchanged. Concretely, at every order the linear operator is that of the flat-space problem, and $\kappa$ enters only through the sources, which become polynomials in $\sigma$. The coefficient of $\epsilon^{2N}\sigma^j$ gives $\tS^{(j)}_{N-j}$. We solved the recursion in exact rational arithmetic through $N=8$ at 24 rational rotation points; an independent implementation agrees for $N\le6$. Since every $\tS_q^{(j)}$ is independent of the sign of $\Lambda$, reversing the sign of $\Lambda$ only flips $\kappa\to-\kappa$, so all statements below hold for either sign of the cosmological constant.

At each order in $\kappa$, $\tS_q^{(j)}$ is a symmetric polynomial of degree $q$ in $(x_1,x_2)$, and all round-sphere locality relations, namely eqs.~\eqref{eq:rel},~\eqref{sm:rel4},~\eqref{sm:rel5}, hold. We have checked this for every
coefficient with $q+j\le8$, i.e.\ through $(K\ell)^{-2(8-q)}$ for $2\le q\le5$. In particular, the $q=2$ relation gives $a=0$ through $(K\ell)^{-12}$. For instance, the explicit expressions for $\tS_q$ read,
\begin{align}
\tS_0={}&-\left(1+12\kappa+144\kappa^2+1792\kappa^3+23040\kappa^4\right)+O(\kappa^5),\nonumber\\
\tS_1={}&\frac{1}{8\pi^2}\left[2-7(x_1+x_2)\right]
+\frac{\kappa}{2\pi^2}\left[7-26(x_1+x_2)\right]
+\frac{\kappa^2}{8\pi^2}\left[378-1473(x_1+x_2)\right]+\frac{3\kappa^3}{2\pi^2}\left[431-1749(x_1+x_2)\right]+O(\kappa^4),\nonumber\\
\tS_2={}&\frac{1}{128\pi^4}\left[-9+27(x_1+x_2)-141(x_1^2+x_2^2)+117x_1x_2\right]+\frac{\kappa}{96\pi^4}\left[-105+348(x_1+x_2)-2042(x_1^2+x_2^2)+1729x_1x_2\right]\nonumber\\
&+\frac{\kappa^2}{432\pi^4}\left[-6888+24681(x_1+x_2)-157870(x_1^2+x_2^2)+135485x_1x_2\right]+O(\kappa^3),
\label{sm:S2lam}\\
\tS_3={}&\frac{1}{4096\pi^6}\left[124-326(x_1+x_2)+900(x_1^2+x_2^2)-372x_1x_2
-8649(x_1^3+x_2^3)+7495x_1x_2(x_1+x_2)\right]\nonumber\\
&+\frac{\kappa}{6144\pi^6}\left[3108-8928(x_1+x_2)+29496(x_1^2+x_2^2)-14748x_1x_2-314689(x_1^3+x_2^3)+272005x_1x_2(x_1+x_2)\right]+O(\kappa^2).\nonumber
\label{sm:S3lam}
\end{align}
These results concern the round three-sphere. The squashed-sphere constraints and the determination of $c=0$ also hold for $\Lambda\neq0$, as will be presented in \cite{GMSZ:toappear}.

\fi

\end{document}